\RequirePackage[T1]{fontenc}
\documentclass[conference,10pt,letterpaper]{IEEEtran}
\usepackage[left=0.66in, right=0.67in, top=0.76in, bottom=1.1in]{geometry}
\IEEEoverridecommandlockouts
\usepackage{amsmath,amssymb,amsthm,bm,booktabs}
\usepackage{tikz,xcolor}
\usepackage[bookmarks=false, hidelinks]{hyperref}
\usepackage{cite}

\newtheorem{theorem}{Theorem}
\newtheorem{definition}{Definition}
\newtheorem{lemma}{Lemma}
\newtheorem{proposition}{Proposition}
\newtheorem{corollary}{Corollary}
\newtheorem{remark}{Remark}
\newtheorem{example}{Example}
\usepackage{balance}

\newcommand{\mat}[1]{\mathbf{#1}}
\newcommand{\vect}[1]{\mathbf{#1}}
\DeclareMathOperator{\rank}{rank}
\DeclareMathOperator{\col}{col}
\DeclareMathOperator{\supp}{supp}
\title{Universal Bandwidth Bounds for Linear Code Conversion in the Global Merge Regime}
\author{
\IEEEauthorblockN{Songping Ge$^{\dagger}$, Anina Gruica$^{\ddagger}$, Han Cai$^{\S}$, Xiaohu Tang$^{\S}$, and Stanislav Kruglik$^{\P}$}
\IEEEauthorblockA{
$^{\dagger}$ School of Mathematics, Southwest Jiaotong University, Chengdu, China\\
$^{\ddagger}$ Institute of Mathematics, University of Zurich, Zurich, Switzerland\\
$^{\S}$ School of Information Science and Technology, Southwest Jiaotong University, Chengdu, China\\
$^{\P}$ Department of Electrical and Photonics Engineering, Technical University of Denmark, Kongens Lyngby, Denmark\\
Email: gesongping@my.swjtu.edu.cn, anina.gruica@math.uzh.ch, hancai@aliyun.com, xhutang@swjtu.edu.cn, stakr@dtu.dk
}
}
\begin{document}
\maketitle
\begin{abstract}
Code conversion allows distributed storage systems to change their coding configurations without fully re-encoding the stored data. Existing studies have mainly focused on specific code families or conversion settings, and bandwidth bounds for conversion between arbitrary linear codes remain limited. In this paper, we study lower bounds on conversion bandwidth in the global merge regime, where multiple initial codewords are merged into a single final codeword. We measure bandwidth as the total data transmitted from the initial nodes and written to the new nodes. We first derive a universal lower bound for arbitrary linear codes using information-theoretic arguments and node partitioning. We then derive a bound for array codes based on their block generalized Hamming weights. Our bounds recover the known access-cost bound for scalar linear codes and can improve the known bandwidth bound for MDS array codes.
\end{abstract}

\section{Introduction}

Distributed storage systems rely on erasure codes to provide data reliability with reduced storage overhead. Different applications require different tradeoffs among storage efficiency, repair cost, and access complexity, which motivates the development of various code families, such as maximum distance separable (MDS) codes~\cite{singleton1964maximum} and locally repairable codes (LRCs)~\cite{gopalan2012locality}.

As storage systems evolve, the coding configurations may need to adapt over time. For example, adapting redundancy levels to variations in device failure rates can reduce storage overhead \cite{kadekodi2019cluster}. However, directly replacing an existing code requires decoding and re-encoding the stored data, resulting in substantial communication and computation costs. Code conversion was introduced to enable efficient transitions between different coding schemes while reducing conversion overhead~\cite{maturana2022convertible}.

Existing studies on code conversion have mainly focused on specific code families and conversion settings. For MDS codes, access-optimal and bandwidth-optimal conversions have been studied in both split and merge regimes \cite{maturana2022convertible,ge2026mds,singhvi2026lowerTIT,maturana2020access,maturana2022bandwidth,maturana2023bandwidth,wang2026lower,wang2026explicit}. For locally repairable codes, several works have investigated conversion while preserving locality properties and derived corresponding bounds and constructions \cite{maturana2023locally,kong2024locally,ge2026locally,chopra2026bandwidthISIT,shi2026bounds}. More recently, conversion into regenerating codes, Reed-Muller codes or polynomial evaluation codes have also been considered \cite{ge2026convertible,yang2026convertible,gruica2026convertible}. Despite these advances, most existing results rely on specific code structures or parameter settings. The problem of characterizing bandwidth requirements for arbitrary linear code conversion remains less understood. Recent work studied scalar linear code conversion in the merge regime for arbitrary linear codes and established bounds based on generalized Hamming weights~\cite{gruica2026linear}.

In this paper, we study bandwidth lower bounds for linear code conversion in the global merge regime, where multiple initial codewords are merged into a single final codeword. Our contributions are summarized as follows.

First, we derive a universal lower bound for conversion between arbitrary linear codes. This bound applies to general linear codes and provides a fundamental constraint on conversion bandwidth. Second, we refine it by considering different partitions of the nodes involved. Third, we use block generalized Hamming weights for array codes and establish a lower bound based on shortened subcodes of the final code. This bound characterizes the effect of the final code’s structure on conversion bandwidth and recovers the existing access-cost bound for arbitrary linear codes \cite{gruica2026linear} and the bandwidth bound for MDS array codes \cite{maturana2023bandwidth}.

\section{Preliminary}
Let $[i]$ denote the subset $\{1,2,\dots,i\}$ for a positive integer $i$ and let $q$ be a prime power. We use $H_q$ to denote entropy computed using logarithms to base $q$. An $(n,k,\alpha)_q$ linear code~$\mathcal C$ over a finite field $\mathbb F_q$ is an injective linear mapping $\mathcal C: \mathbb F_q^{\alpha k}\to \mathbb F_q^{\alpha n}$. A codeword $\mathbf c=(\mathbf c_1,\mathbf c_2,\dots,\mathbf c_n)\in\mathcal C$ is stored across $n$ nodes, with node $i$ storing the vector $\mathbf c_i\in\mathbb F_q^\alpha$ of $\alpha$ subsymbols. The integer $\alpha\ge1$ is called the packetization level. The generator matrix $\mathbf G$ of $\mathcal C$ is an $\alpha k\times \alpha n$ matrix with full rank over $\mathbb F_q$ such that $\mathcal C=\{ \mathbf m \mathbf G : \mathbf m\in\mathbb F_q^{\alpha k} \}$ where $\mathbf m$ is called a message vector.

In this paper, we consider the code conversion problem in the merge regime following the theoretical framework introduced in \cite{maturana2022convertible}, and the generalization thereof from \cite{ge2026mds}. We denote $k_\mathbf I=(k_{I_1},k_{I_2},\dots, k_{I_\lambda})$ and $n_\mathbf I=(n_{I_1},n_{I_2},\dots, n_{I_\lambda})$ for an integer $\lambda>1$, where $1\le k_{I_i}\le n_{I_i}$. For simplicity of exposition, we focus on the global merge regime, in which multiple initial codewords are merged into a single final codeword.

\begin{definition}
	A convertible code $(\mathcal C_\mathbf I,\mathcal C_F, \sigma)$ in the merge regime with parameters $(n_\mathbf I, k_\mathbf I,n_F,k_F,\alpha)$ consists of
	\begin{enumerate}
		\item $\lambda$ initial codes $\{\mathcal C_{I_i}\}$, where $\mathcal C_{I_i}$ is an $(n_{I_i},k_{I_i},\alpha)_q$ code for all $i\in[\lambda]$;
		\item a final code $\mathcal C_F$ with parameters $(n_F,k_F,\alpha)_q$;
		\item an injective conversion map $\sigma: \mathcal C_\mathbf I= \prod_{i=1}^{\lambda}\mathcal C_{I_i}\to \mathcal C_F$.
	\end{enumerate}
\end{definition}

We require $k_F=\sum_{i=1}^{\lambda}k_{I_i}$. Unless stated otherwise, all conversion maps are linear and information-preserving. For each $i\in[\lambda]$, let $V_i$ be the node index set of the $i$th initial code $\mathcal C_{I_i}$, with $|V_i|=n_{I_i}$. The total initial node set is the disjoint union $V=\bigsqcup_{i\in[\lambda]}V_i$.

We partition the nodes $V$ from the initial codes into two sets: First, the \textit{unchanged} node set $U_i\subseteq V_i$ consists of the nodes kept both in initial code $\mathcal C_{I_i}$ and final code $\mathcal C_F$ for $i\in[\lambda]$. Second, the \textit{retired} node set $P_i=V_i\setminus U_i$ consists of the nodes which are not unchanged for $i\in[\lambda]$. Therefore, the total unchanged node set is $U = \bigsqcup_i U_i$ and the retired node set is $P = \bigsqcup_i P_i$. The nodes in the final code are partitioned into two sets: the \textit{unchanged} nodes $U$, whose contents are retained from the initial codes, and the newly \textit{written} nodes~$W$. Thus, the final node set is $U\sqcup W$.

 Let $\mathbf G_{I_i}\in\mathbb F_q^{\alpha k_{I_i}\times \alpha n_{I_i}}$ be the generator matrix of the initial code $\mathcal C_{I_i}$ for $i\in[\lambda]$. Then, the generator matrix
\begin{equation*}
	\mat G_{\mathbf I}=\operatorname{diag}(\mat G_{I_1},\ldots,\mat G_{I_\lambda})
	=\begin{bmatrix}
		\mat G_{I_1}&0&\cdots&0\\
		0&\mat G_{I_2}&\cdots&0\\
		\vdots&\vdots&\ddots&\vdots\\
		0&0&\cdots&\mat G_{I_\lambda}
	\end{bmatrix}.
\end{equation*}
defines code $\mathcal C_{\mathbf I}$. Let $\mathbf G_F\in\mathbb F_q^{\alpha k_F\times \alpha n_F}$ be a generator matrix of the final code $\mathcal C_F$. For the given node set $S$, let $\mathbf G_\mathbf I|_S$ and $\mathbf G_F|_S$ be the corresponding column vectors in $\mathbf G_\mathbf I$ and $\mathbf G_F$, respectively. Therefore, given message vector  $\mathbf m_i$ for $i\in[\lambda]$, denoted as $\mathbf m=(\mathbf m_1,\mathbf m_2,\dots,\mathbf m_\lambda)$, we have $\sigma(\mathbf m\mathbf G_\mathbf I)=\mathbf m\mathbf G_F$,
\begin{equation*}
    \mathbf m \mathbf G_\mathbf I|_S= \mathbf m \mathbf G_F|_S,
\end{equation*}
for any $S\subseteq U$ and, without loss of generality,
\begin{equation*}
    \mathbf G_\mathbf I|_U = \mathbf G_F|_U.
\end{equation*}
Thus, we denote $\mathbf G_F = (\mathbf G_F|_U, \mathbf G_F|_W)$, $\mathbf x=\mathbf m\mathbf G_\mathbf I$ and can specify written nodes in $\mathbf y=\mathbf m\mathbf G_F=(\mathbf m\mathbf G_F|_U, \mathbf y_W)$ as $\vect y_W=\vect m\mat G_{F}|_W$.

\begin{figure}[t]
\centering
\tikzset{every picture/.style={line width=0.75pt, scale=0.6}} 

\begin{tikzpicture}[x=0.75pt,y=0.75pt,yscale=-1,xscale=1]

\draw  [color={rgb, 255:red, 74; green, 144; blue, 226 }  ,draw opacity=1 ] (56.67,51) -- (93.67,51) -- (93.67,88) -- (56.67,88) -- cycle ;
\draw  [color={rgb, 255:red, 74; green, 144; blue, 226 }  ,draw opacity=1 ] (123.33,51) -- (160.33,51) -- (160.33,88) -- (123.33,88) -- cycle ;
\draw  [color={rgb, 255:red, 245; green, 166; blue, 35 }  ,draw opacity=1 ] (164,51) -- (201,51) -- (201,88) -- (164,88) -- cycle ;
\draw  [color={rgb, 255:red, 245; green, 166; blue, 35 }  ,draw opacity=1 ] (232.67,51.67) -- (269.67,51.67) -- (269.67,88.67) -- (232.67,88.67) -- cycle ;
\draw  [color={rgb, 255:red, 74; green, 144; blue, 226 }  ,draw opacity=1 ] (305.33,51) -- (342.33,51) -- (342.33,88) -- (305.33,88) -- cycle ;
\draw  [color={rgb, 255:red, 74; green, 144; blue, 226 }  ,draw opacity=1 ] (372,51) -- (409,51) -- (409,88) -- (372,88) -- cycle ;
\draw  [color={rgb, 255:red, 245; green, 166; blue, 35 }  ,draw opacity=1 ] (412.67,51) -- (449.67,51) -- (449.67,88) -- (412.67,88) -- cycle ;
\draw  [color={rgb, 255:red, 245; green, 166; blue, 35 }  ,draw opacity=1 ] (481.33,51.67) -- (518.33,51.67) -- (518.33,88.67) -- (481.33,88.67) -- cycle ;
\draw  [color={rgb, 255:red, 74; green, 144; blue, 226 }  ,draw opacity=1 ] (124.67,245.67) -- (161.67,245.67) -- (161.67,282.67) -- (124.67,282.67) -- cycle ;
\draw  [color={rgb, 255:red, 74; green, 144; blue, 226 }  ,draw opacity=1 ] (191.33,245.67) -- (228.33,245.67) -- (228.33,282.67) -- (191.33,282.67) -- cycle ;
\draw  [color={rgb, 255:red, 74; green, 144; blue, 226 }  ,draw opacity=1 ] (233.33,245.67) -- (270.33,245.67) -- (270.33,282.67) -- (233.33,282.67) -- cycle ;
\draw  [color={rgb, 255:red, 74; green, 144; blue, 226 }  ,draw opacity=1 ] (300,245.67) -- (337,245.67) -- (337,282.67) -- (300,282.67) -- cycle ;
\draw  [color={rgb, 255:red, 126; green, 211; blue, 33 }  ,draw opacity=1 ] (342.67,245) -- (379.67,245) -- (379.67,282) -- (342.67,282) -- cycle ;
\draw  [color={rgb, 255:red, 126; green, 211; blue, 33 }  ,draw opacity=1 ] (466,245) -- (503,245) -- (503,282) -- (466,282) -- cycle ;
\draw  [color={rgb, 255:red, 126; green, 211; blue, 33 }  ,draw opacity=1 ] (383.33,245) -- (420.33,245) -- (420.33,282) -- (383.33,282) -- cycle ;
\draw  [color={rgb, 255:red, 208; green, 2; blue, 27 }  ,draw opacity=1 ] (56.67,136.33) -- (93.67,136.33) -- (93.67,173.33) -- (56.67,173.33) -- cycle ;
\draw  [color={rgb, 255:red, 208; green, 2; blue, 27 }  ,draw opacity=1 ] (123.33,136.33) -- (160.33,136.33) -- (160.33,173.33) -- (123.33,173.33) -- cycle ;
\draw  [color={rgb, 255:red, 208; green, 2; blue, 27 }  ,draw opacity=1 ] (164,136.33) -- (201,136.33) -- (201,173.33) -- (164,173.33) -- cycle ;
\draw  [color={rgb, 255:red, 208; green, 2; blue, 27 }  ,draw opacity=1 ] (232.67,137) -- (269.67,137) -- (269.67,174) -- (232.67,174) -- cycle ;
\draw  [color={rgb, 255:red, 208; green, 2; blue, 27 }  ,draw opacity=1 ] (305.33,136.33) -- (342.33,136.33) -- (342.33,173.33) -- (305.33,173.33) -- cycle ;
\draw  [color={rgb, 255:red, 208; green, 2; blue, 27 }  ,draw opacity=1 ] (372,136.33) -- (409,136.33) -- (409,173.33) -- (372,173.33) -- cycle ;
\draw  [color={rgb, 255:red, 208; green, 2; blue, 27 }  ,draw opacity=1 ] (412.67,136.33) -- (449.67,136.33) -- (449.67,173.33) -- (412.67,173.33) -- cycle ;
\draw  [color={rgb, 255:red, 208; green, 2; blue, 27 }  ,draw opacity=1 ] (481.33,137) -- (518.33,137) -- (518.33,174) -- (481.33,174) -- cycle ;
\draw [color={rgb, 255:red, 208; green, 2; blue, 27 }  ,draw opacity=1 ]   (75.17,88) -- (75.17,134.33) ;
\draw [shift={(75.17,136.33)}, rotate = 270] [color={rgb, 255:red, 208; green, 2; blue, 27 }  ,draw opacity=1 ][line width=0.75]    (10.93,-3.29) .. controls (6.95,-1.4) and (3.31,-0.3) .. (0,0) .. controls (3.31,0.3) and (6.95,1.4) .. (10.93,3.29)   ;
\draw [color={rgb, 255:red, 208; green, 2; blue, 27 }  ,draw opacity=1 ]   (141.83,88) -- (141.83,134.33) ;
\draw [shift={(141.83,136.33)}, rotate = 270] [color={rgb, 255:red, 208; green, 2; blue, 27 }  ,draw opacity=1 ][line width=0.75]    (10.93,-3.29) .. controls (6.95,-1.4) and (3.31,-0.3) .. (0,0) .. controls (3.31,0.3) and (6.95,1.4) .. (10.93,3.29)   ;
\draw [color={rgb, 255:red, 208; green, 2; blue, 27 }  ,draw opacity=1 ]   (182.5,88) -- (182.5,134.33) ;
\draw [shift={(182.5,136.33)}, rotate = 270] [color={rgb, 255:red, 208; green, 2; blue, 27 }  ,draw opacity=1 ][line width=0.75]    (10.93,-3.29) .. controls (6.95,-1.4) and (3.31,-0.3) .. (0,0) .. controls (3.31,0.3) and (6.95,1.4) .. (10.93,3.29)   ;
\draw [color={rgb, 255:red, 208; green, 2; blue, 27 }  ,draw opacity=1 ]   (251.17,88.67) -- (251.17,135) ;
\draw [shift={(251.17,137)}, rotate = 270] [color={rgb, 255:red, 208; green, 2; blue, 27 }  ,draw opacity=1 ][line width=0.75]    (10.93,-3.29) .. controls (6.95,-1.4) and (3.31,-0.3) .. (0,0) .. controls (3.31,0.3) and (6.95,1.4) .. (10.93,3.29)   ;
\draw [color={rgb, 255:red, 208; green, 2; blue, 27 }  ,draw opacity=1 ]   (323.83,88) -- (323.83,134.33) ;
\draw [shift={(323.83,136.33)}, rotate = 270] [color={rgb, 255:red, 208; green, 2; blue, 27 }  ,draw opacity=1 ][line width=0.75]    (10.93,-3.29) .. controls (6.95,-1.4) and (3.31,-0.3) .. (0,0) .. controls (3.31,0.3) and (6.95,1.4) .. (10.93,3.29)   ;
\draw [color={rgb, 255:red, 208; green, 2; blue, 27 }  ,draw opacity=1 ]   (390.5,88) -- (390.5,134.33) ;
\draw [shift={(390.5,136.33)}, rotate = 270] [color={rgb, 255:red, 208; green, 2; blue, 27 }  ,draw opacity=1 ][line width=0.75]    (10.93,-3.29) .. controls (6.95,-1.4) and (3.31,-0.3) .. (0,0) .. controls (3.31,0.3) and (6.95,1.4) .. (10.93,3.29)   ;
\draw [color={rgb, 255:red, 208; green, 2; blue, 27 }  ,draw opacity=1 ]   (431.17,88) -- (431.17,134.33) ;
\draw [shift={(431.17,136.33)}, rotate = 270] [color={rgb, 255:red, 208; green, 2; blue, 27 }  ,draw opacity=1 ][line width=0.75]    (10.93,-3.29) .. controls (6.95,-1.4) and (3.31,-0.3) .. (0,0) .. controls (3.31,0.3) and (6.95,1.4) .. (10.93,3.29)   ;
\draw [color={rgb, 255:red, 208; green, 2; blue, 27 }  ,draw opacity=1 ]   (499.83,88.67) -- (499.83,135) ;
\draw [shift={(499.83,137)}, rotate = 270] [color={rgb, 255:red, 208; green, 2; blue, 27 }  ,draw opacity=1 ][line width=0.75]    (10.93,-3.29) .. controls (6.95,-1.4) and (3.31,-0.3) .. (0,0) .. controls (3.31,0.3) and (6.95,1.4) .. (10.93,3.29)   ;
\draw  [color={rgb, 255:red, 208; green, 2; blue, 27 }  ,draw opacity=1 ] (78.33,175) .. controls (78.32,179.67) and (80.64,182.01) .. (85.31,182.02) -- (413.35,183.05) .. controls (420.02,183.07) and (423.34,185.41) .. (423.33,190.08) .. controls (423.34,185.41) and (426.68,183.09) .. (433.35,183.12)(430.35,183.11) -- (495.98,183.31) .. controls (500.65,183.32) and (502.99,181) .. (503,176.33) ;
\draw  [color={rgb, 255:red, 208; green, 2; blue, 27 }  ,draw opacity=1 ] (413.33,199.27) .. controls (413.33,193.78) and (417.78,189.33) .. (423.27,189.33) .. controls (428.75,189.33) and (433.2,193.78) .. (433.2,199.27) .. controls (433.2,204.75) and (428.75,209.2) .. (423.27,209.2) .. controls (417.78,209.2) and (413.33,204.75) .. (413.33,199.27) -- cycle ;
\draw [color={rgb, 255:red, 208; green, 2; blue, 27 }  ,draw opacity=1 ]   (423.27,209.2) -- (362.9,244) ;
\draw [shift={(361.17,245)}, rotate = 330.04] [color={rgb, 255:red, 208; green, 2; blue, 27 }  ,draw opacity=1 ][line width=0.75]    (10.93,-3.29) .. controls (6.95,-1.4) and (3.31,-0.3) .. (0,0) .. controls (3.31,0.3) and (6.95,1.4) .. (10.93,3.29)   ;
\draw [color={rgb, 255:red, 208; green, 2; blue, 27 }  ,draw opacity=1 ]   (423.27,209.2) -- (402.86,243.28) ;
\draw [shift={(401.83,245)}, rotate = 300.91] [color={rgb, 255:red, 208; green, 2; blue, 27 }  ,draw opacity=1 ][line width=0.75]    (10.93,-3.29) .. controls (6.95,-1.4) and (3.31,-0.3) .. (0,0) .. controls (3.31,0.3) and (6.95,1.4) .. (10.93,3.29)   ;
\draw [color={rgb, 255:red, 208; green, 2; blue, 27 }  ,draw opacity=1 ]   (423.27,209.2) -- (482.77,243.99) ;
\draw [shift={(484.5,245)}, rotate = 210.31] [color={rgb, 255:red, 208; green, 2; blue, 27 }  ,draw opacity=1 ][line width=0.75]    (10.93,-3.29) .. controls (6.95,-1.4) and (3.31,-0.3) .. (0,0) .. controls (3.31,0.3) and (6.95,1.4) .. (10.93,3.29)   ;

\draw (142,30.07) node [anchor=north west][inner sep=0.75pt]  [font=\small,color={rgb, 255:red, 74; green, 144; blue, 226 }  ,opacity=1 ]  {$U_{1}$};
\draw (389.33,30.73) node [anchor=north west][inner sep=0.75pt]  [font=\small,color={rgb, 255:red, 74; green, 144; blue, 226 }  ,opacity=1 ]  {$U_{2}$};
\draw (241.33,30.07) node [anchor=north west][inner sep=0.75pt]  [font=\small,color={rgb, 255:red, 245; green, 166; blue, 35 }  ,opacity=1 ]  {$P_{1}$};
\draw (496,29.4) node [anchor=north west][inner sep=0.75pt]  [font=\small,color={rgb, 255:red, 245; green, 166; blue, 35 }  ,opacity=1 ]  {$P_{2}$};
\draw (94.67,60.73) node [anchor=north west][inner sep=0.75pt]  [color={rgb, 255:red, 74; green, 144; blue, 226 }  ,opacity=1 ]  {$\cdots $};
\draw (201.33,60.07) node [anchor=north west][inner sep=0.75pt]  [color={rgb, 255:red, 245; green, 166; blue, 35 }  ,opacity=1 ]  {$\cdots $};
\draw (342.67,59.4) node [anchor=north west][inner sep=0.75pt]  [color={rgb, 255:red, 74; green, 144; blue, 226 }  ,opacity=1 ]  {$\cdots $};
\draw (450.67,60.73) node [anchor=north west][inner sep=0.75pt]  [color={rgb, 255:red, 245; green, 166; blue, 35 }  ,opacity=1 ]  {$\cdots $};
\draw (162.67,255.4) node [anchor=north west][inner sep=0.75pt]  [color={rgb, 255:red, 74; green, 144; blue, 226 }  ,opacity=1 ]  {$\cdots $};
\draw (271.33,255.4) node [anchor=north west][inner sep=0.75pt]  [color={rgb, 255:red, 74; green, 144; blue, 226 }  ,opacity=1 ]  {$\cdots $};
\draw (431.33,254.73) node [anchor=north west][inner sep=0.75pt]  [color={rgb, 255:red, 126; green, 211; blue, 33 }  ,opacity=1 ]  {$\cdots $};
\draw (444,287.73) node [anchor=north west][inner sep=0.75pt]  [font=\small,color={rgb, 255:red, 126; green, 211; blue, 33 }  ,opacity=1 ]  {$W$};
\draw (94.67,146.07) node [anchor=north west][inner sep=0.75pt]  [color={rgb, 255:red, 208; green, 2; blue, 27 }  ,opacity=1 ]  {$\cdots $};
\draw (201.33,146.07) node [anchor=north west][inner sep=0.75pt]  [color={rgb, 255:red, 208; green, 2; blue, 27 }  ,opacity=1 ]  {$\cdots $};
\draw (342.67,145.4) node [anchor=north west][inner sep=0.75pt]  [color={rgb, 255:red, 208; green, 2; blue, 27 }  ,opacity=1 ]  {$\cdots $};
\draw (450.67,146.07) node [anchor=north west][inner sep=0.75pt]  [color={rgb, 255:red, 208; green, 2; blue, 27 }  ,opacity=1 ]  {$\cdots $};
\draw (62.67,60.4) node [anchor=north west][inner sep=0.75pt]  [color={rgb, 255:red, 74; green, 144; blue, 226 }  ,opacity=1 ]  {$\mathbf{x}_{v}$};
\draw (62.67,145.73) node [anchor=north west][inner sep=0.75pt]  [color={rgb, 255:red, 208; green, 2; blue, 27 }  ,opacity=1 ]  {$\mathbf{d}_{v}$};
\draw (51.33,29.67) node [anchor=north west][inner sep=0.75pt]  [font=\small,color={rgb, 255:red, 74; green, 144; blue, 226 }  ,opacity=1 ] [align=left] {unchanged};
\draw (182.67,29.67) node [anchor=north west][inner sep=0.75pt]  [font=\small,color={rgb, 255:red, 245; green, 166; blue, 35 }  ,opacity=1 ] [align=left] {retired};
\draw (297.33,30.33) node [anchor=north west][inner sep=0.75pt]  [font=\small,color={rgb, 255:red, 74; green, 144; blue, 226 }  ,opacity=1 ] [align=left] {unchanged};
\draw (432.67,30.33) node [anchor=north west][inner sep=0.75pt]  [font=\small,color={rgb, 255:red, 245; green, 166; blue, 35 }  ,opacity=1 ] [align=left] {retired};
\draw (132.67,285.67) node [anchor=north west][inner sep=0.75pt]  [font=\small,color={rgb, 255:red, 74; green, 144; blue, 226 }  ,opacity=1 ] [align=left] {unchanged};
\draw (230.33,286.07) node [anchor=north west][inner sep=0.75pt]  [font=\small,color={rgb, 255:red, 74; green, 144; blue, 226 }  ,opacity=1 ]  {$U_{1} ,U_{2}$};
\draw (376,285.67) node [anchor=north west][inner sep=0.75pt]  [font=\small,color={rgb, 255:red, 126; green, 211; blue, 33 }  ,opacity=1 ] [align=left] {written};
\draw (520.33,91.67) node [anchor=north west][inner sep=0.75pt]  [font=\small,color={rgb, 255:red, 208; green, 2; blue, 27 }  ,opacity=1 ] [align=left] {Local\\packet};
\draw (82.67,8.67) node [anchor=north west][inner sep=0.75pt]  [font=\small] [align=left] {Initial codeword};
\draw (342.67,8.53) node [anchor=north west][inner sep=0.75pt]   [align=left] {Initial codeword};
\draw (270,308.53) node [anchor=north west][inner sep=0.75pt]  [font=\small] [align=left] {Final codeword};
\draw (76.67,100.27) node [anchor=north west][inner sep=0.75pt]  [color={rgb, 255:red, 208; green, 2; blue, 27 }  ,opacity=1 ]  {$f_{v}$};
\draw (520.67,150.53) node [anchor=north west][inner sep=0.75pt]  [font=\small,color={rgb, 255:red, 208; green, 2; blue, 27 }  ,opacity=1 ] [align=left] {Transmit\\data};
\draw (521.33,201.2) node [anchor=north west][inner sep=0.75pt]  [font=\small,color={rgb, 255:red, 208; green, 2; blue, 27 }  ,opacity=1 ] [align=left] {Compute \\symbols};
\draw (414.67,190.53) node [anchor=north west][inner sep=0.75pt]  [font=\footnotesize,color={rgb, 255:red, 208; green, 2; blue, 27 }  ,opacity=1 ] [align=left] {C};
\draw (130,255.73) node [anchor=north west][inner sep=0.75pt]  [color={rgb, 255:red, 74; green, 144; blue, 226 }  ,opacity=1 ]  {$\mathbf{x}_{v}$};
\end{tikzpicture}
\caption{Model of data transmitted in conversion. In conversion procedure, each initial node $v$ stores $\mathbf x_v$ and transmits a packet $\mathbf d_v=f_v(\mathbf x_v)$. The coordinator computes written symbols using transmitted data in packets.}
\label{fig_conversion}
\end{figure}
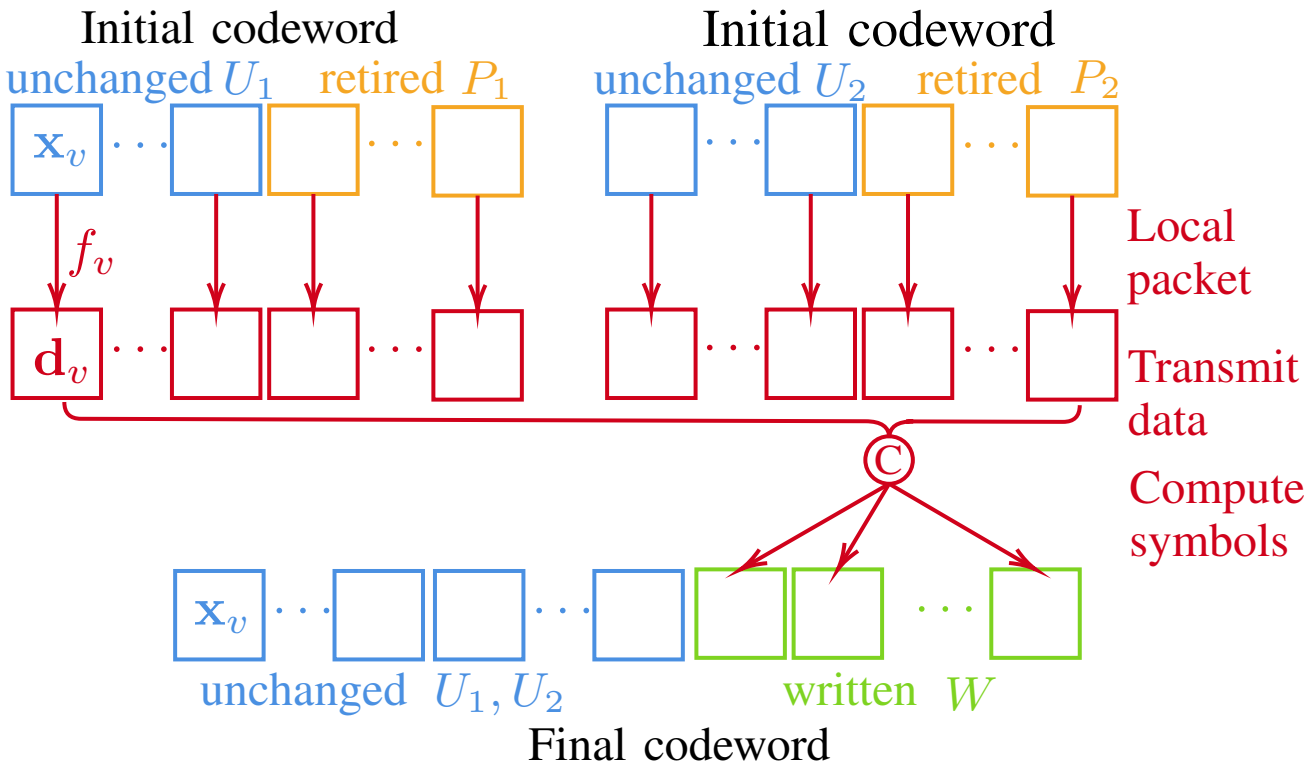

We now describe the data transmitted during conversion; see
Figure~\ref{fig_conversion}. Each initial node $v\in V$ stores
$\mathbf x_v=\mathbf m(\mathbf G_{\mathbf I}|_{\{v\}})$ and sends a packet $\mathbf d_v=f_v(\mathbf x_v)\in\mathbb F_q^{\beta_v}$, where $f_v:\mathbb F_q^\alpha\to\mathbb F_q^{\beta_v}$ is deterministic function and $\beta_v$ is the number of field symbols transmitted by node~$v$. The coordinator reconstructs the contents $\mathbf y_W$ of the newly written nodes from the collection of packets $\mathbf d_V=(\mathbf d_v)_{v\in V}$. Hence,
\begin{equation}
    H_q(\mathbf y_W\mid\mathbf d_V)=0.
    \label{eq:protocol}
\end{equation}

Writing each node in $W$ requires $\alpha$ subsymbols.
The \textit{total bandwidth} is the sum of the \textit{read bandwidth}
$\gamma_R$ and the \textit{write bandwidth} $\gamma_W$:
\begin{equation*}
    \gamma=\gamma_R+\gamma_W
    =\sum_{v\in V}\beta_v+\alpha|W|.
\end{equation*}

\section{Universal Bandwidth Bound}\label{sec:universal}
Fixing the unchanged nodes in the initial and final codes also
fixes the retired initial nodes and the newly written final nodes. For this fixed pattern, the minimum read bandwidth lies
between $0$ and $\alpha k_F$. To derive a lower bound, consider an arbitrary subset $S\subseteq V$ of initial nodes and condition on their stored contents $\mathbf x_S$.
Given $\mathbf x_S$, what is the minimum amount of data
$\sum_{v\in V\setminus S}\beta_v$ that the remaining nodes must
transmit to reconstruct $\mathbf y_W$?

In what follows, $\mathbf m$ denotes a uniformly distributed
random message vector. We use the same notation for the induced
random vectors $\mathbf x=\mathbf m\mathbf G_{\mathbf I}$,
$\mathbf y=\mathbf m\mathbf G_F$, and
$\mathbf d_v=f_v(\mathbf x_v)$ for $v\in V$. Then,
\begin{equation*}
\begin{split}
	\rho_S &\triangleq H_q(\vect y_W\mid\vect x_S) \\ 
	&= H_q(\mathbf y_W, \mathbf x_S) - H_q(\mathbf x_S) \\
	&= \rank[\mat G_\mathbf I|_S,\mat G_{F}|_W]- \rank(\mathbf G_\mathbf I|_S),
\end{split}
\end{equation*}
and $H_q(\mathbf d_v)\le \beta_v$ since $\mathbf d_v\in\mathbb F_q^{\beta_v}$. According to \eqref{eq:protocol}, we have
\begin{equation}\label{eqn:key}
\begin{split}
	\rho_S &\le H_q(\mathbf y_W, \mathbf d_{V\setminus S}\mid \mathbf x_S) \\
	&= H_q(\mathbf d_{V\setminus S}\mid \mathbf x_S) + H_q(\mathbf y_W \mid \mathbf d_{V\setminus S}, \mathbf x_S) \\
	&= H_q(\mathbf d_{V\setminus S}\mid \mathbf x_S) \\
	&\le \sum_{v\in V\setminus S}H_q(\mathbf d_v) 
	\le \sum_{v\in V\setminus S}\beta_v.
\end{split}
\end{equation}

\begin{proposition}\label{prop:rank}
Given $\mathcal C_\mathbf I, \mathcal C_F$ with fixed $U$, any convertible code $(\mathcal C_\mathbf I, \mathcal C_F,\sigma)$ satisfies $\gamma_R\ge \Delta_{\min}$, where $\Delta_{\min}$ is the minimum of $\sum_{i\in V}b_i$ such that $(b_i)_{i\in V}\in\{ 0,1,\dots,\alpha \}^{|V|}$ and
\begin{equation}
	 \sum_{i\in V\setminus S}b_i\ge\rho_S
\label{eq:ranklp}
\end{equation}
for any $S\subseteq V$.
\end{proposition}

\begin{proof}
Since each node stores only $\alpha$ subsymbols, we can assume
$\beta_v\le\alpha$ without loss of generality, as transmitting the entire node is sufficient whenever $\beta_v>\alpha$. The actual packet-length vector $(\beta_v)_{v\in V}$ satisfies
\begin{equation}\label{eq:basic}
    \gamma_R=\sum_{v\in V}\beta_v,\
    \sum_{v\in V\setminus S}\beta_v\ge\rho_S
    \quad\text{for all } S\subseteq V.
\end{equation}
Thus, setting $b_v=\beta_v$ for all $v\in V$ gives a feasible
solution with objective value
$\gamma_R$. Hence, the optimal value is no greater than
$\gamma_R$, proving the proposition.
\end{proof}

Subsequently, we consider a subset of message vectors which can further refine the bound in Proposition \ref{prop:rank} by analyzing the distribution of the remaining information in $\mathbf y_W$ after $\mathbf x_S$ is given. Define
\begin{equation*}
    \mathcal M(\mathbf x_S) = \{ \mathbf m\in\mathbb F_q^{\alpha k_F} : \mathbf m\mathbf G_\mathbf I|_S=\mathbf x_S \}.
\end{equation*}
Note that each $\mathbf d_v$ is determined by the data $\mathbf x_v$ stored at initial node $v$. While Proposition~\ref{prop:rank} treats the transmitted data from all nodes in $V\setminus S$ jointly, by the subadditivity of entropy, partitioning $V\setminus S$ into different groups may yield a stronger bound than Proposition~\ref{prop:rank}. 

Let $\mathcal A=\{A_1,A_2,\dots,A_m\}$ be a partition of $V\setminus S$ into $m\ge 2$ nonempty subsets. For $h\in[m]$, conditioned on $\mathbf x_S$, the data stored in initial nodes $A_h$ are
\begin{equation*}
    \mathbf x_{A_h} = \mathbf m\mathbf G_\mathbf I|_{A_h},\
    \mathbf m\in \mathcal{M}(\mathbf x_S).
\end{equation*}
Let $\mathbf L_S$ be an $(\alpha k_F-\rank(\mathbf G_\mathbf I|_S))\times \alpha k_F$ full row rank matrix such that
\begin{equation*}
    \mathbf L_S \mathbf G_\mathbf I|_S = \mathbf0.
\end{equation*}
Then, $\mathbf L_S \mathbf G_\mathbf I|_{A_h}$ describes the information in the initial nodes $A_h$ that is not determined by $\mathbf x_S$ since
\begin{equation*}
\begin{split}
    H_q(\mathbf x_{A_h} \mid \mathbf x_S)
    &= \rank[\mathbf G_\mathbf I|_S, \mathbf G_\mathbf I|_{A_h}] - \rank(\mathbf G_\mathbf I|_S) \\
    &= \rank(\mathbf L_S\mathbf G_\mathbf I|_{A_h})
\end{split}
\end{equation*}
Similarly, $\mathbf L_S\mathbf G_F|_W$ describes the information in the final nodes $W$ that is not determined by $\mathbf x_S$, i.e.,
\begin{equation*}
    H_q(\mathbf y_W\mid \mathbf x_S) 
    = \rho_S
    = \rank(\mathbf L_S\mathbf G_F|_W).
\end{equation*}
Therefore, the information required by the written nodes $W$ and also contained in the initial nodes $A_h$ is $\mathcal L_W \cap \mathcal L_h$, where
\begin{equation*}
    \mathcal L_W \triangleq \col(\mat L_S\mat G_{F}|_W),\  
    \mathcal L_h \triangleq \col(\mat L_S\mat G_\mathbf I|_{A_h}).
\end{equation*}
We further derive the following lemma.

\begin{lemma}\label{lem:part}
Given $\mathcal C_\mathbf I, \mathcal C_F$ with fixed $U$, then any convertible code $(\mathcal C_\mathbf I, \mathcal C_F,\sigma)$ satisfies
\begin{equation}
H_q(\vect d_{V\setminus S}\mid\vect x_S)
\ge \rho_S+\frac{\rho_S-\eta_{S,\mathcal A}}{m-1}
\label{eq:partcut}
\end{equation}
for every $S\subseteq V$ and partition $\mathcal A$, where
\begin{equation*}
    \eta_{S,\mathcal A} = \dim\left( \sum_{h=1}^m \mathcal L_W \cap \mathcal L_h \right).
\end{equation*}
\end{lemma}

\begin{proof}
    Since $\mathcal L_W \cap \mathcal L_h \subseteq \mathcal L_W$ for $h\in[m]$, there exists a matrix $\mathbf Q\in\mathbb F_q^{\alpha|W|\times \eta_{S,\mathcal A}}$ such that
    \begin{equation*}
        \col(\mathbf L_S\mathbf G_F|_W\mathbf Q) 
        = \sum_{h=1}^m \mathcal L_W \cap \mathcal L_h
        \triangleq \mathcal J.
    \end{equation*}
    Let $\mathbf c=\mathbf y_W\mathbf Q=\mathbf m\mathbf G_F|_W\mathbf Q$. Then,
    \begin{equation*}
    \begin{split}
        H_q(\mathbf c\mid \mathbf x_S)
        &= \rank[\mathbf G_\mathbf I|_S, \mathbf G_F|_W\mathbf Q] - \rank(\mathbf G_\mathbf I|_S) \\
        &= \rank(\mathbf L_S\mathbf G_F|_W\mathbf Q)
        =\eta_{S,\mathcal A}.
    \end{split}
    \end{equation*}
    Thus, we have
    \begin{align}\label{eqn6}
    	H_q(\mathbf y_W \mid \mathbf c, \mathbf x_S) \nonumber
    	&= H_q(\mathbf y_W,\mathbf c \mid \mathbf x_S) - H_q(\mathbf c\mid \mathbf x_S) \nonumber\\
    	&= H_q(\mathbf y_W\mid \mathbf x_S) + H_q(\mathbf c\mid\mathbf y_W,\mathbf x_S)-\eta_{S,\mathcal A} \nonumber\\
    	&=\rho_S-\eta_{S,\mathcal A},
    \end{align}
    where the final equation holds by $\mathbf c=\mathbf y_W\mathbf Q$. Moreover,
    \begin{equation*}
    \begin{split}
    	&I_q(\mathbf y_W;\mathbf x_{A_h}\mid\mathbf c,\mathbf x_S)\\
    	&=H_q(\mathbf y_W\mid \mathbf c,\mathbf x_S) - H_q(\mathbf y_W\mid \mathbf x_{A_h},\mathbf c,\mathbf x_S)\\
    	&=\rho_S-\eta_{S,\mathcal A} - (\dim(\mathcal L_h+\mathcal L_W)-\dim(\mathcal L_h+\mathcal J))\\
    	&= \rho_S-\eta_{S,\mathcal A} -(\dim\mathcal L_W-\dim\mathcal J) \\
    	&=0,
    \end{split}
    \end{equation*}
    where the second equation comes from
    \begin{equation*}
    \begin{split}
    	&H_q(\mathbf y_W\mid \mathbf x_{A_h},\mathbf c,\mathbf x_S)\\
    	&=\rank[\mathbf G_F|_W,\mathbf G_F|_W\mathbf Q,\mathbf G_\mathbf I|_S,\mathbf G_\mathbf I|_{A_h}]-\rank(\mathbf G_\mathbf I|_S)\\
    	&\quad - \rank[\mathbf G_F|_W\mathbf Q,\mathbf G_\mathbf I|_S,\mathbf G_\mathbf I|_{A_h}]+\rank(\mathbf G_\mathbf I|_S)\\
    	&=\rank(\mathbf L_S[\mathbf G_F|_W,\mathbf G_F|_W\mathbf Q,\mathbf G_\mathbf I|_{A_h}]) \\
    	&\quad -\rank(\mathbf L_S[\mathbf G_F|_W\mathbf Q,\mathbf G_\mathbf I|_{A_h}])\\
    	&=\dim(\mathcal L_h+\mathcal L_W)-\dim(\mathcal L_h+\mathcal J),
    \end{split}
    \end{equation*}
    and the third equation holds by $\mathcal L_W\cap \mathcal L_h=\mathcal J\cap \mathcal L_h$. Recall that $H_q(\mathbf d_{A_h}\mid\mathbf x_{A_h})=0$. We further derive that
    \begin{equation*}
    	0
    	\le I_q(\mathbf y_W;\mathbf d_{A_h}\mid\mathbf c,\mathbf x_S)
    	\le I_q(\mathbf y_W;\mathbf x_{A_h}\mid\mathbf c,\mathbf x_S)
    	=0.
    \end{equation*}
    Thus,
    \begin{equation}\label{eqn:lem1-1}
    \begin{split}
    	0&=I_q(\mathbf y_W;\mathbf d_{A_h}\mid\mathbf c,\mathbf x_S)\\
    	&= H_q(\mathbf d_{A_h}\mid \mathbf c,\mathbf x_S) - H_q(\mathbf d_{A_h}\mid \mathbf c,\mathbf x_S,\mathbf y_W)\\
    	&=H_q(\mathbf d_{A_h}\mid \mathbf c,\mathbf x_S) - H_q(\mathbf d_{A_h}\mid\mathbf x_S,\mathbf y_W),
    \end{split}
    \end{equation}
    where the last equation holds by $\mathbf c=\mathbf y_W\mathbf Q$. Denote $e=H_q(\vect d_{V\setminus S}\mid\vect y_W,\vect x_S)$. On the one hand,
    \begin{equation*}
    \begin{split}
    	\rho_S+e
    	&= H_q(\mathbf y_W\mid \mathbf x_S) + H_q(\vect d_{V\setminus S}\mid\vect y_W,\vect x_S)\\
    	&= H_q(\mathbf y_W,\mathbf d_{V\setminus S}\mid \mathbf x_S)\\
    	&= H_q(\mathbf d_{V\setminus S}\mid \mathbf x_S)+H_q(\mathbf y_W\mid\mathbf d_{V\setminus S},\mathbf x_S)\\
    	&= H_q(\mathbf d_{V\setminus S}\mid \mathbf x_S),
    \end{split}
    \end{equation*}
    where the last equation comes from \eqref{eq:protocol} and $H_q(\mathbf d_S\mid\mathbf x_S)=0$. On the other hand, by \eqref{eqn6},
    \begin{equation*}
    \begin{split}
    	&(\rho_S-\eta_{S,\mathcal A})+e\\
    	&= H_q(\mathbf y_W\mid\mathbf c,\mathbf x_S)+H_q(\vect d_{V\setminus S}\mid\vect y_W,\vect x_S)\\
    	&=H_q(\mathbf y_W\mid\mathbf c,\mathbf x_S)+H_q(\vect d_{V\setminus S}\mid\vect y_W,\mathbf c,\vect x_S)\\
    	&=H_q(\mathbf y_W,\mathbf d_{V\setminus S}\mid\mathbf c,\mathbf x_S)\\
    	&=H_q(\mathbf d_{V\setminus S}\mid\mathbf c,\mathbf x_S)+H_q(\mathbf y_W\mid \mathbf d_{V\setminus S},\mathbf c,\mathbf x_S)\\
    	&\le\sum_{h=1}^{m}H_q(\mathbf d_{A_h}\mid \mathbf c,\mathbf x_S)
        =\sum_{h=1}^{m}H_q(\mathbf d_{A_h}\mid \mathbf y_W,\mathbf x_S)
    	\le me,
    \end{split}
    \end{equation*}
    where the second equation holds by $\mathbf c=\mathbf y_W \mathbf Q$, the first inequality comes from the subadditivity of entropy and $H_q(\vect y_W\mid\vect d_{V\setminus S},\vect c,\vect x_S)=0$, and the last equation holds by \eqref{eqn:lem1-1}. Therefore, the conclusion \eqref{eq:partcut} holds by $e\ge \frac{\rho_S-\eta_{S,\mathcal A}}{m-1}$.
\end{proof}

Lemma \ref{lem:part} describes the effect of the partition of $V\setminus S$ on the lower bound $H_q(\mathbf d_{V\setminus S}\mid\mathbf x_S)$. For a fixed $S$, different partitions yield different lower bounds. Combining with \eqref{eqn:key}, we can further directly derive conclusions similar to Proposition \ref{prop:rank} as follows.

\begin{proposition}\label{prop2}
Given $\mathcal C_\mathbf I, \mathcal C_F$ with fixed $U$, any convertible code $(\mathcal C_\mathbf I, \mathcal C_F,\sigma)$ satisfies $\gamma_R\ge \Delta_{\mathrm{part}}$, where $\Delta_{\mathrm{part}}$ is the minimum of $\sum_{i\in V}b_i$ such that $(b_i)_{i\in V}\in\{ 0,1,\dots,\alpha \}^{|V|}$ and
\begin{equation*}
	\sum_{i\in V\setminus S}b_i\ge\rho_S^{\max}
\end{equation*}
for every $S\subseteq V$, and
\begin{equation*}
	\rho_S^{\max} = \begin{cases}
		\max_{\mathcal A} \left\{ \rho_S+\frac{\rho_S-\eta_{S,\mathcal A}}{m-1} \right\}, &\mbox{if } |V\setminus S|\ge 2, \\
		\rho_S, &\mbox{if } |V\setminus S|<2.
	\end{cases}
\end{equation*}
\end{proposition}

In fact, the lower bound in Proposition \ref{prop2} is at least as strong as that in Proposition \ref{prop:rank}. We have following main conclusion.

\begin{theorem}\label{thm:main}
Given $\mathcal C_\mathbf I, \mathcal C_F$ with fixed $U$, any convertible code $(\mathcal C_\mathbf I, \mathcal C_F,\sigma)$ satisfies 
\begin{equation*}
\gamma\ge\alpha|W|+\Delta_{\mathrm{part}}\ge\alpha|W|+\Delta_{\min}.
\end{equation*}
\end{theorem}

\begin{proof}
	It is sufficient to prove $\rho_S^{\max}\ge \rho_S$. If $|V\setminus S|<2$, then $\rho_S^{\max}=\rho_S$. If $|V\setminus S|\ge 2$, for any partition $\mathcal A$, then
	\begin{equation*}
		\rho_S^{\max}
		\ge \rho_S+ \frac{\rho_S-\eta_{S,\mathcal A}}{m-1}
		\ge \rho_S,
	\end{equation*}
	since $m\ge 2$ and 
	\begin{equation*}
		\eta_{S,\mathcal A}
		= \dim\left( \sum_{h=1}^m \mathcal L_W \cap \mathcal L_h \right)
		\le \dim(\mathcal L_W)
		=\rho_S.
	\end{equation*}
	Combining two cases, we complete the proof.
\end{proof}

At the end of this section, we consider the special case of scalar code, i.e., $\alpha=1$.


	

\begin{corollary}\label{cor:scalar}
For scalar linear codes, i.e., $\alpha=1$, the minimum read bandwidth $\gamma_R^*$ for a fixed conversion satisfies $\gamma_R^*=\Delta_{\min}=\Delta_{\rm part}$.
\end{corollary}

\begin{proof}
Let $(b_i)_{i\in V}$ be an optimal feasible solution of Proposition~\ref{prop:rank} and define $R=\{v\in V:b_v=1\}$. Since $\alpha=1$, $\sum_{i\in V}b_i=|R|=\Delta_{\min}$. Taking $S=R$ in Proposition~\ref{prop:rank} gives $0=\sum_{i\in V\setminus R}b_i\ge\rho_R$, and hence $H_q(\mathbf y_W\mid\mathbf x_R)=0$. Thus, reading $\mathbf x_v$ from every $v\in R$ is sufficient to recover $\mathbf y_W$, giving $\gamma_R^*\le |R|=\Delta_{\min}$. Together with Proposition~\ref{prop:rank}, we have $\gamma_R^*=\Delta_{\min}$. Applying Proposition~\ref{prop2} to this conversion yields $\Delta_{\rm part}\le\gamma_R^*=\Delta_{\min}$. Since $\Delta_{\rm part}\ge\Delta_{\min}$ by Theorem~\ref{thm:main}, the result follows.
\end{proof}

\section{Block Generalized Weights} 
In Section \ref{sec:universal}, we derive lower bounds from the conditional entropy between the initial and final codes. In this section, we use block generalized Hamming weights (GHWs) to characterize the dimensions of shortened subcodes arising in the conversion.

First, we introduce some necessary concepts. For an array code, we consider the Hamming weight over nodes rather than subsymbols. For a codeword $\mathbf c=(\mathbf c_1,\mathbf c_2,\dots,\mathbf c_n)\in(\mathbb F_q^\alpha)^n$, define its block support as $\supp(\mathbf c)\triangleq\{i\in[n]:\mathbf c_i\ne\mathbf0\}$. For a linear subcode $\mathcal D\subseteq\mathcal C$, define $\supp(\mathcal D)\triangleq\bigcup_{\mathbf c\in\mathcal D}\supp(\mathbf c)$. Then, the $a$-th block GHW of a linear array code $\mathcal C$ is defined as
\begin{equation*}
    d_a^{\mathrm{blk}}(\mathcal C)
    \triangleq \min_{\substack{\mathcal D\subseteq\mathcal C\\ \dim\mathcal D=a}} |\supp(\mathcal D)|,\
    1\le a\le\dim\mathcal C.
\end{equation*}
For a node subset $S\subseteq[n]$, define the shortened subcode
\begin{equation*}
    \mathcal C(S) \triangleq \{\mathbf c\in\mathcal C:\mathbf c_S\triangleq(\mathbf c_i)_{i\in S}=\mathbf0\}.
\end{equation*}
Since every codeword in $\mathcal C(S)$ is supported on $S^c$, the block GHWs characterize the maximum dimension of such a shortened subcode. In particular, for $0\le s\le n$, define
\begin{equation*}
    \nu_{\mathcal C}(s)
    \triangleq \max_{S\subseteq[n], |S^c|\le s} \dim\mathcal C(S).
\end{equation*}
Then, $\nu_{\mathcal C}(s)
    =\max\left( \{0\}\cup \{a:d_a^{\mathrm{blk}}(\mathcal C)\le s\} \right)$.

Second, compared to Section \ref{sec:universal} which considered fixed $\mathbf x_S$, this section considers some fixed initial codes. Let $\mathcal C_{F}^{J}$ be the subcode of final codewords obtained by setting $\mathbf m_i=0$ for every $i\notin J\subseteq[\lambda]$, and let $\mathbf G_F^J$ denote its generator matrix. For ease of notation,
define
\begin{equation*}
    U_J=\bigcup_{i\in J}U_i,\
    E_J=\bigcup_{i\in J}E_i,\
    K_J=\sum_{i\in J}\alpha k_{I_i},
\end{equation*}
where $E_i\subseteq U_i$ for $i\in J$. Recall $V$ is the total initial node set.

\begin{proposition}\label{prop:erasure}
Given $\mathcal C_{\mathbf I}$ and $\mathcal C_F$ with fixed $U$, any convertible code $(\mathcal C_{\mathbf I},\mathcal C_F,\sigma)$ satisfies
$\gamma_R\ge \Delta_{\min}\ge \Delta_{\mathrm{GHW}}$, where $\Delta_{\mathrm{GHW}}$ is the minimum of $\sum_{i\in V}b_i$ such that $(b_i)_{i\in V}\in \{0,1,\dots,\alpha\}^{|V|}$ and
\begin{equation}\label{eqn7}
\sum_{i\in J}\sum_{j\in P_i\cup E_i}b_j
\ge K_J-\nu_{\mathcal C_F^J}(|E_J|)-\alpha|U_J\setminus E_J|
\end{equation}
for every nonempty set $J\subseteq[\lambda]$ and every choice $E_i\subseteq U_i,i\in J$ for $i\in J$.
\end{proposition}

\begin{proof}
Let $(b_i)_{i\in V}$ be a feasible solution of Proposition \ref{prop:rank}. For any nonempty set $J\subseteq[\lambda]$, choose $S=\bigcup_{i\notin J}V_i\cup\bigcup_{i\in J}(U_i\setminus E_i)$. Then, $V\setminus S=\bigcup_{i\in J}(P_i\cup E_i)$.
By Proposition \ref{prop:rank}, we have $\sum_{i\in V\setminus S}b_i =\sum_{i\in J}\sum_{j\in P_i\cup E_i}b_j \ge \rho_S$. Let $E_J^c=(U\sqcup W)\setminus E_J$ and $J^c=[\lambda]\setminus J$. Moreover,
\begin{equation*}
\begin{split}
    \rho_S
    &=H_q(\mathbf y_W\mid\mathbf m_{J^c},\mathbf x_{U_J\setminus E_J})\\
    &=H_q(\mathbf y_W,\mathbf x_{U_J\setminus E_J}\mid\mathbf m_{J^c})-H_q(\mathbf x_{U_J\setminus E_J}\mid\mathbf m_{J^c}) \\
    &=H_q(\mathbf y_W,\mathbf y_{U_J\setminus E_J}\mid\mathbf m_{J^c})-H_q(\mathbf x_{U_J\setminus E_J}\mid\mathbf m_{J^c}) \\
    &=H_q(\mathbf y_{E_J^c}\mid\mathbf m_{J^c})-H_q(\mathbf x_{U_J\setminus E_J}\mid\mathbf m_{J^c})\\
    &\ge (K_J-\dim\mathcal C_F^J(E_J^c))-\alpha|U_J\setminus E_J|\\
    &\ge K_J-\nu_{\mathcal C_F^J}(|E_J|)-\alpha|U_J\setminus E_J|,
\end{split}
\end{equation*}
where the second inequality follows from $\dim\mathcal C_F^J(E_J^c) \le \nu_{\mathcal C_F^J}(|E_J|)$. This completes the proof.
\end{proof}

Proposition \ref{prop:erasure} gives a constraint for every choice of $E_i\subseteq U_i$. We next average these constraints over all $E_i$ of the same size. 

\begin{proposition}\label{cor:ghw}
Given $\mathcal C_{\mathbf I}$ and $\mathcal C_F$ with fixed $U$, any convertible code $(\mathcal C_{\mathbf I},\mathcal C_F,\sigma)$ satisfies $\gamma_R\ge\Delta_{\mathrm{avg}}$, where $\Delta_{\mathrm{avg}}$ is the minimum of $\sum_{i\in V}b_i$ such that $(b_i)_{i\in V}\in \{0,1,\dots,\alpha\}^{|V|}$ and
\begin{equation}\label{eq:average}
\begin{split}
    &\sum_{i\in J} \left( \frac{e_i}{|U_i|}\sum_{v\in U_i}b_v+\sum_{v\in P_i}b_v \right) \\
    &\ge K_J -\alpha\sum_{i\in J}(|U_i|-e_i) -\nu_{\mathcal C_F^J} \left(\sum_{i\in J}e_i\right)
\end{split}
\end{equation}
for every nonempty $J\subseteq[\lambda]$ and every integer tuple
$(e_i)_{i\in J}$ with $0\le e_i\le |U_i|$, where $e_i/|U_i|\triangleq0$ if $e_i=|U_i|=0$.
\end{proposition}

\begin{proof}
For fixed $e_i$, average \eqref{eqn7} in Proposition \ref{prop:erasure} over all $E_i\subseteq U_i$ with $|E_i|=e_i$. For $e_i>0$,
\begin{equation*}
    \frac{1}{\binom{|U_i|}{e_i}} \sum_{E_i\subseteq U_i,|E_i|=e_i} \sum_{v\in E_i}b_v=\frac{\binom{|U_i|-1}{e_i-1}}{\binom{|U_i|}{e_i}} \sum_{v\in U_i}b_v
    =\frac{e_i}{|U_i|} \sum_{v\in U_i}b_v.
\end{equation*}
For $e_i=0$, both sides in the above equation are zero. Averaging \eqref{eqn7} in Proposition \ref{prop:erasure} derives the conclusion.
\end{proof}

\begin{theorem}\label{thm:ghw}
Given $\mathcal C_{\mathbf I}$ and $\mathcal C_F$ with fixed $U$, any convertible code $(\mathcal C_{\mathbf I},\mathcal C_F,\sigma)$ satisfies $\gamma\ge \alpha|W|+\Delta_{\rm GHW}\ge \alpha|W|+\Delta_{\rm avg}$.
\end{theorem}

\begin{proof}
Fix a nonempty $J\subseteq[\lambda]$ and a tuple $(e_i)_{i\in J}$. Since Proposition~\ref{prop:erasure} holds for every choice of $E_i\subseteq U_i$ with $|E_i|=e_i$, averaging~\eqref{eqn7} over all such choices yields~\eqref{eq:average} in Proposition~\ref{cor:ghw}. Hence, the optimal feasible solution $(b_i)_{i\in V}$ of Proposition~\ref{prop:erasure} is feasible for Proposition~\ref{cor:ghw}. Then, $\Delta_{\rm GHW}=\sum_{i\in V}b_i\ge\Delta_{\rm avg}$, which completes the proof.
\end{proof}


\begin{remark}\label{rem1}
The proposed bounds recover two existing bounds as special cases. 
For $\alpha=1$, Proposition~\ref{cor:ghw} with $J=\{i\}$ and 
$s_i=\min\{|U_i|,d_a(\mathcal C_F)-1\}$ gives
\begin{equation*}
\begin{split}
    &\sum_{v\in U_i}b_v+\sum_{v\in P_i}b_v \\
    &\ge\max_{1\le a\le k_{I_i}}
    \left\{k_{I_i}-a+1-(|U_i|-d_a(\mathcal C_F)+1)^+\right\},
\end{split}
\end{equation*}
which recovers the scalar bound in~\cite[Prop.~9]{gruica2026linear}, where $d_a$ denotes the $a$-th generalized Hamming weight as defined in \cite{wei1991generalized}.

For MDS array codes, let $n_{I_i}=k+r_{I},i\in[\lambda]$ and $n_{F}=\lambda k+r_{F}$. Since $\mathcal C_F^J\subseteq\mathcal C_F$, we have $\nu_{\mathcal C_F^J}(s)\le\nu_{\mathcal C_F}(s)$. Since $\mathcal C_{F}$ is MDS, we have $d_a^{\rm blk}(\mathcal C_{F})=r_{F}+\left\lceil\frac{a}{\alpha}\right\rceil$, and hence $\nu_{\mathcal C_{F}}(s)=\alpha\max\{s-r_{F},0\}$. Moreover, the MDS property gives $|U_i|\le k$ for every $i\in[\lambda]$. Applying the averaged constraints with $J=\{i\}$ gives
\begin{equation*}
    \sum_{v\in U_i\cup P_i}b_v
    \ge
    \alpha
    \begin{cases}
        k, & r_{F}\ge |U_i|,\\
        k-|U_i|+r_{F},
        & r_{F}\le |U_i|,\ r_{I}\ge r_{F},\\
        r_{I}+k-\frac{|U_i|r_{I}}{r_{F}},
        & r_{I}<r_{F}\le |U_i|.
    \end{cases}
\end{equation*}
The resulting bound on $\gamma$ is minimized at $|U_i|=k$. Hence,
\begin{equation*}
    \gamma\ge\alpha r_{F}+\lambda\alpha
    \begin{cases}
    k,& r_{F}\ge k,\\
    r_{F},& 0\le r_{F}<k,\ r_{I}\ge r_{F},\\[1mm]
    r_{I}+k(1-\frac{r_{I}}{r_{F}}),
    & r_{I}<r_{F}<k,
    \end{cases}
\end{equation*}
which is the MDS conversion bound in~\cite[Thm.~4]{maturana2023bandwidth}.
\end{remark}

The known bounds in Remark~\ref{rem1} are recovered from the bound $\Delta_{\rm avg}$. The following example shows that in general, the strict inequality $\Delta_{\rm GHW}> \Delta_{\rm avg}$ can hold.

\begin{example}\label{ex:strict}
Let $\alpha=2$ and $\lambda=2$. For each $i\in[2]$, let $\mathcal C_{I_i}$ be a systematic $[7,6]$ MDS array code with message $\mathbf m_i=(m_{i,1},\ldots,m_{i,6})$ and codeword $\mathbf x_i=(m_{i,1},\ldots,m_{i,6},p_i)$. Let $\mathcal C_{F}$ be a systematic $[15,12]$ MDS array code with message $(\mathbf m_1,\mathbf m_2)$ and codeword $\mathbf y=(\mathbf m_1,\mathbf m_2,q_1,q_2,q_3)$. The six systematic nodes of each initial code are unchanged, so $|U_1|=|U_2|=6$, $|P_1|=|P_2|=1$, and $|W|=3$. For each $i\in[2]$, $\nu_{\mathcal C_{F}^{\{i\}}}(s)=\min\{12,2\max\{s-3,0\}\}$. Direct evaluation gives $\Delta_{\rm GHW}=24>20=\Delta_{\rm avg}$. Hence, our GHW bound gives $\gamma\ge30$, whereas the known MDS bound gives $\gamma\ge26$. Moreover, reading one parity node and any five unchanged systematic nodes from each initial code is sufficient to recover both messages, attaining $\gamma=30$. Thus, the bound in Proposition \ref{prop:erasure} is tight and strictly improves the known MDS bound in~\cite[Thm.~4]{maturana2023bandwidth}.
\end{example}

\section{Conclusion}

In this paper, we study bandwidth lower bounds for linear code conversion in the global merge regime. We first derive a universal lower bound for arbitrary linear codes. By considering partitions of the converted nodes, we further strengthen this bound. Moreover, we use block generalized Hamming weights for array codes and establish a bound based on shortened subcodes of the final code. The proposed bounds provide a unified framework for lower bounding the bandwidth requirements of linear code conversion and recover existing scalar and array MDS conversion bounds as special cases.

Future work includes extending the proposed framework to other conversion regimes and investigating tighter bounds for specific classes of array codes.

\section*{Generative-AI use disclosure}
The authors used OpenAI Codex (GPT-6 Astra, Max mode) during the development and preparation of this manuscript. It assisted in exploring and stress-testing proof strategies, formulating and refining intermediate lemmas, checking calculations, identifying possible logical gaps, and refining portions of the exposition within sections III and IV. The authors independently verified every mathematical statement, proof, and reference appearing in the final manuscript and assume full responsibility for its contents. Stanislav Kruglik gratefully acknowledges OpenAI for providing access to its models through the ChatGPT for Academic Researchers program.
\balance
\bibliographystyle{IEEEtran}
\bibliography{ourbib}
\end{document}